\documentclass[aps,pra,noshowpacs,twocolumn,preprintnumbers,superscriptaddress,floatfix]{revtex4-2}
\usepackage{bm}
\usepackage{amsmath, amssymb, amsthm}
\usepackage{graphicx}
\usepackage[colorlinks=true, citecolor=blue, urlcolor=blue, linkcolor=blue]{hyperref}
\usepackage{braket}

\usepackage{lmodern}
\usepackage{graphicx}
\usepackage{subfigure}
\usepackage{braket}
\usepackage{fancyhdr}
\allowdisplaybreaks[4]
\usepackage{mathrsfs}
\usepackage{gensymb}
\usepackage{float}

\def \tr#1{\textrm{#1}}
\graphicspath{ {./image/} }

\begin{document}
\title{Minimizing the sampling budget for cavity-assisted nondestructive atom-number readout using Bayesian inference and unsupervised clustering}

\author{Xiao-Xiao Song}
\affiliation{College of Physics, Sichuan University, Chengdu 610065, China}

\author{Jian-Song Pan}
\email{panjsong@scu.edu.cn}
\affiliation{College of Physics, Sichuan University, Chengdu 610065, China}
\affiliation{\begin{tabular}[t]{@{}c@{}}Key Laboratory of High Energy Density Physics and Technology of Ministry of Education, Sichuan\\University, Chengdu 610065, China\end{tabular}}

\author{Yonggang Yan}
\email{YanYonggang@scu.edu.cn}
\affiliation{College of Physics, Sichuan University, Chengdu 610065, China}

\begin{abstract}
High-fidelity, nondestructive monitoring of atomic quantum states is crucial for quantum applications. Coupling atoms to an optical cavity provides a route to such measurement: the atom-cavity coupling imprints the intracavity atom number on the cavity transmission spectrum, allowing it to be inferred from the transmitted light with minimal disturbance. Here we quantify the minimum number of randomly sampled detunings sufficient to identify the intracavity atom number at a fixed accuracy using Bayesian estimation and unsupervised machine learning. For atom numbers \(N=0,1,2\) near the conditions of a recent experiment by Lukin's group~\cite{Grinkemeyer25}, we find that several randomly sampled detunings reach \(95\%\) accuracy and a few tens of samples reach \(99.96\%\) accuracy with Bayesian estimation. The Bayesian decision is evaluated by Monte Carlo with $10^4$ simulated readouts per atom number, while the Chernoff asymptote describes the large-sample error decay. Unsupervised $K$-means clustering with a kernel density feature, which assumes no statistical model, requires a minimum number of sampling points of the same order as Bayesian estimation for atom-number discrimination. The sampling budgets are insensitive to parameter drift within the experimental uncertainties and decrease further in the good-cavity limit. In the weak-coupling limit, we find that the minimum sample number is approximately inversely proportional to the cooperativity.
\end{abstract}

\maketitle

\section{INTRODUCTION}\label{901}
High-fidelity detection and nondestructive monitoring of atomic quantum states are crucial for atom-based quantum techniques, such as quantum simulation~\cite{Georgescu14, Ebadi21, Feng26, Bloch12, Gross17, GonzalezCuadra25, Johnson14}, quantum metrology~\cite{Giovannetti11, Clerk10, Fiderer21, Shen25, Hamza26, Liang26}, and quantum computation~\cite{Grinkemeyer25, DiVincenzo95, Gyongyosi19, Manetsch25, Sharma25, Saffman25, Bergou21, Lukin01, Saffman10, Bluvstein22, Scholl21, Ebadi21, Ebadi22}. A conventional projective measurement, such as fluorescence imaging, destroys the measured state and therefore cannot be repeated indefinitely on a qubit that must remain coherent~\cite{Khandelwal25, Su25, Yokoyama26, Ott16, Covey19, Miranda15, MuziFalconi25}. Error correction in quantum computating even requires fast, accurate readout of check operators while preserving the encoded state, followed by real-time feedback~\cite{Xu24, Bluvstein22, Bluvstein24, Pecorari25, Zhou25}. This combination of speed, fidelity, and minimal measurement backaction has become a crucial challenge for neutral-atom processors~\cite{Jaksch00, Levine19, Wang25}.

Atom-cavity coupling provide a natural setting for nondestructive detection~\cite{Haroche06}. In the high-cooperativity regime, the coherent coupling between an atom and the cavity exceeds the relevant dissipation rates, so that atomic information is mapped onto the cavity field and carried by the transmitted light while the probe remains weak~\cite{Hood98,Haas14}. Recently, Lukin and co-workers placed neutral atoms inside a high-cooperativity optical cavity, resolved atom-number-dependent transmission spectra, and used the transmitted light for fast nondestructive readout~\cite{Grinkemeyer25}. Within this setting, reducing the perturbation to the atomic state favors weaker atom-cavity coupling, but weaker coupling also makes the transmission spectra for different atom numbers overlap more strongly and become harder to distinguish in a short readout. Increasing the coupling improves the spectral separation, but enhances the measurement disturbance and undermines the nondestructive character of the readout. Efficient spectral discrimination methods are therefore essential for achieving fast, high-fidelity atom-number measurement under this trade-off.

\begin{figure*}[t]
\centering
\includegraphics[width=1 \linewidth]{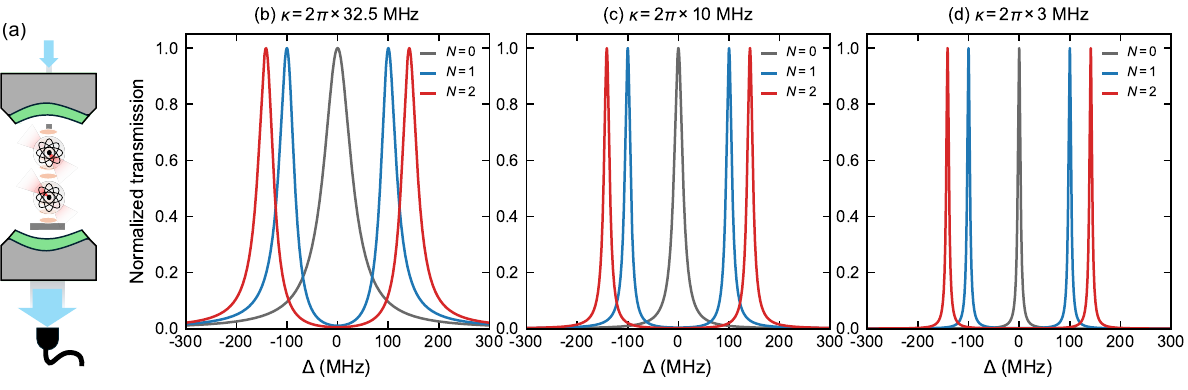}
\caption{Model and transmission spectra. (a) Schematic diagram of the Febry-P\'erot fiber cavity (FPFC). (b) Normalized transmission spectra with fixed parameters. (c)(d): As $\kappa$ decreases, the normalized transmission spectra become sharper and easier to distinguish. }
\label{fig1}
\end{figure*}

Here we develop data-analysis methods for identifying the intracavity atom number from transmission spectra. When the measurement likelihood is known, we formulate the readout as a Bayesian hypothesis test, evaluate the optimal finite-sample decision by Monte Carlo simulation, and use the Chernoff information to describe the asymptotic error decay~\cite{Chernoff52, Nielsen13, D'Anjou21}. When the noise distribution is not fully specified, we instead use unsupervised $K$-means clustering with kernel-density features~\cite{Seif18, Yan25, Baireuther18, Krastanov17, Torlai17, vanNieuwenburg17a, vanNieuwenburg17b, Carrasquilla17, Wetzel17, Magesan15}. Unlike supervised machine-learning readout, this approach requires neither labeled data nor an explicit statistical model. Taking the parameters of the recent optical-cavity experiment~\cite{Grinkemeyer25} as a benchmark, we show that about several randomly sampled detunings distinguish \(N=0,1,2\) with \(95\%\) accuracy and about twenty samples reach \(99.96\%\). The model-free classifier approaches the Bayesian performance at the \(95\%\) level, the sampling budgets remain nearly unchanged under parameter drift within the experimental uncertainties, and the required number of samples decreases further in the good-cavity limit. Weakly-coupling analysis suggests that as the coupling weakens, the spectra for different atom numbers become increasingly similar, and the required sample number rises rapidly. We find the required sample number is approximately inversely proportional to the cooperativity $C$ in the weak-coupling limit, i.e., $n_{\min}\propto 1/C^{a}$ with $1<a<2$. The unsupervised classifier which stays close to the Bayesian optimum at strong coupling degrades much faster. Few-sample readout therefore relies on a sufficiently large cooperativity. These results provide practical design rules for fast, high-fidelity atom-number readout and establish a route toward real-time nondestructive monitoring in cavity-based quantum processors.

In the rest of this paper, we present the atom-cavity model and the Bayesian methods in Sec.~\ref{902}, including random spectral sampling, the optimal decision rule, and the Chernoff asymptote. In Sec.~\ref{903}, we apply these methods to pairwise and three-class atom-number discrimination at fixed parameters and determine the minimum sampling budgets at \(95\%\) and \(99.96\%\) accuracy. Sec.~\ref{904} introduces the unsupervised $K$-means analysis based on moment and kernel-density features and compares it with the Bayesian benchmark. In Sec.~\ref{905a}, we analyze the cases with the parameter drift within the experimental uncertainties, good-cavity limit and weak-coupling limit. Finally, Sec.~\ref{905} briefly summarizes our findings.

\section{Model and Bayesian methods}\label{902}
We consider a hybrid system in which atoms are trapped in a Fabry--P\'erot fiber cavity (FPFC), as shown in Fig.~\ref{fig1}(a)~\cite{Grinkemeyer25}. The single-mode input fiber and multi-mode output fiber are placed with their end faces facing each other and spaced approximately $100\ \mu \tr{m}$ apart. By using optical tweezers, $^{87}\tr{Rb}$ atoms can be positioned in the beat region where the $850\ \tr{nm}$ trap mode and the $780\ \tr{nm}$ detection mode overlap significantly. This can maximize the coupling strength $g$ between the atoms and the cavity. During readout, the weak circularly polarized probe light $\sigma^+$ which is resonant with $D_2$ line of $^{87}\tr{Rb}$ is injected into the cavity through the input port. The transmitted light is measured at the output port. Depending on the number of atoms in the cavity, the corresponding transmitted spectra exhibit distinct features. In the weak-probe limit, the atom-cavity system is described by the retarded Green's function~\cite{Grinkemeyer25,Tiecke14},
\begin{align}
G_N(\Delta)=\frac{1}{\Delta+\tr{i}\kappa-\frac{Ng^2}{\Delta+\tr{i}\gamma}},\quad N=0,1,2...
\end{align}
where $N$ is the number of atoms coupled to the cavity. $\Delta = \omega - \omega_0$ is the probe detuning and $\omega_0$ is the resonant frequency. $\kappa$ is the decay rate, representing the photon leakage loss from the cavity. $g$ is the coherent coupling strength between the atom and the cavity. $\gamma$ represents intrinsic atomic dissipation.

The relationship between the transmission spectrum function $A_N(\Delta)$ and  the retarded Green's function is
\begin{align}
A_N(\Delta)=-2\tr{Im}\{G_N(\Delta)\},
\end{align}
thereby we can obtain
\begin{align}
A_N(\Delta)=\frac{2\left(\kappa + \frac{Ng^2\gamma}{\Delta^2+\gamma^2}\right)}{\left(\Delta-\frac{Ng^2\Delta}{\Delta^2+\gamma^2}\right)^2+\left(\kappa+\frac{Ng^2\gamma}{\Delta^2+\gamma^2}\right)^2}.
\end{align}
Considering the strong-coupled region, we fix the parameters as $g=2\pi\times 100\ \tr{MHz}$, $\kappa=2\pi\times 32.5\ \tr{MHz}$, and $\gamma=2\pi\times 3\ \tr{MHz}$. Under this convention, we can define the cooperativity $C=\frac{4g^2}{2\kappa\cdot 2\gamma}=\frac{g^2}{\kappa\gamma}$, and get $C=102.6$ after we substitute the above values. The normalized transmission spectra of $N$ atoms coupled to the cavity are shown in Fig.~\ref{fig1}(b). $N=0,1,2$ represent the spectrum of bare cavity state (gray), single-atom coupled state (blue), and double-atom coupled state (red) respectively. We can see that the bare cavity state only has a single peak near the resonant frequency where the detuning $\Delta = 0$. Both single-atom coupled state and double-atom coupled state split into two peaks away from the resonant frequency, and the splitting of the double-atom coupled state is greater than that of the single-atom coupled state which is due to the vacuum Rabi splitting.

We need to extract several frequency points randomly from each transmission spectrum. For this reason we rewrite the transmission spectrum function into a normalized probability density distribution function by using
\begin{align}
p_N(\Delta)=\frac{A_N(\Delta)}{\int A_N(\Delta')\tr{d}\Delta'},
\end{align}
and then use the inverse CDF sampling method to achieve random sampling. We calculate the cumulative integral of the probability density distribution function to obtain a uniform distribution from 0 to 1. And then we randomly and uniformly extract $n$ independent sampling points to form a set of samples $X = (x_{1},x_{2},...,x_{n})$. Thereby each sampling point $x_{i}$ corresponds to a detuning point $\Delta_{i}$ of the transmission spectrum $A_N(\Delta)$.

A measurement is conducted independently at $n$ points, resulting in a set of samples. The probability is the likelihood of a certain result $X$ occurring under the given parameter $\lambda$, denoted as $p(X) = p(X|\lambda)$. The likelihood is defined as the possibility of inferring parameter $\lambda$ given a certain result $X$, denoted as $L(\lambda) = L(\lambda|X)$. For the same event, the result and the parameter are mutually corresponding therefore the probability and the likelihood are numerically equal. We consider the simple hypothesis $H_N$. Under the fixed parameter $\lambda_N\ (=g, \kappa)$, the likelihood of the sample $L_N(X)$ can be written in the form of a product
\begin{align}
L_N(X)=p_N(X)=\prod_{i=1}^{n}p_N(x_i).
\end{align}
We can make pairwise comparisons of the hypotheses based on the Neyman-Pearson lemma~\cite{NeymanPearson33}: The likelihood ratio test is the most powerful test between two simple hypotheses. With equal priors, the Bayesian optimal decision of three-category classification can be expressed as:
\begin{align}
\hat{N}=\arg \max_{N\in \{0,1,2\}} L_N(X).\label{301}
\end{align}
Here $\arg \max$ is an operator, indicating that when $N$ takes the values of $\{0,1,2\}$, it is used to find the value of $N=\hat{N}$ that enables the subsequent function to reach its maximum. Specifically, for the given sample data $X$, the operator traverses the candidate category set $N\in \{0, 1, 2\}$ and calculates the corresponding likelihood for each one. Finally, the category with the highest likelihood is determined as the prediction result. This process is essentially consistent with the likelihood ratio test under the Neyman-Pearson lemma, which involves selecting the hypothesis category that best explains the current observed data.

\begin{figure}[t]
\centering
\includegraphics[width=1.01 \linewidth]{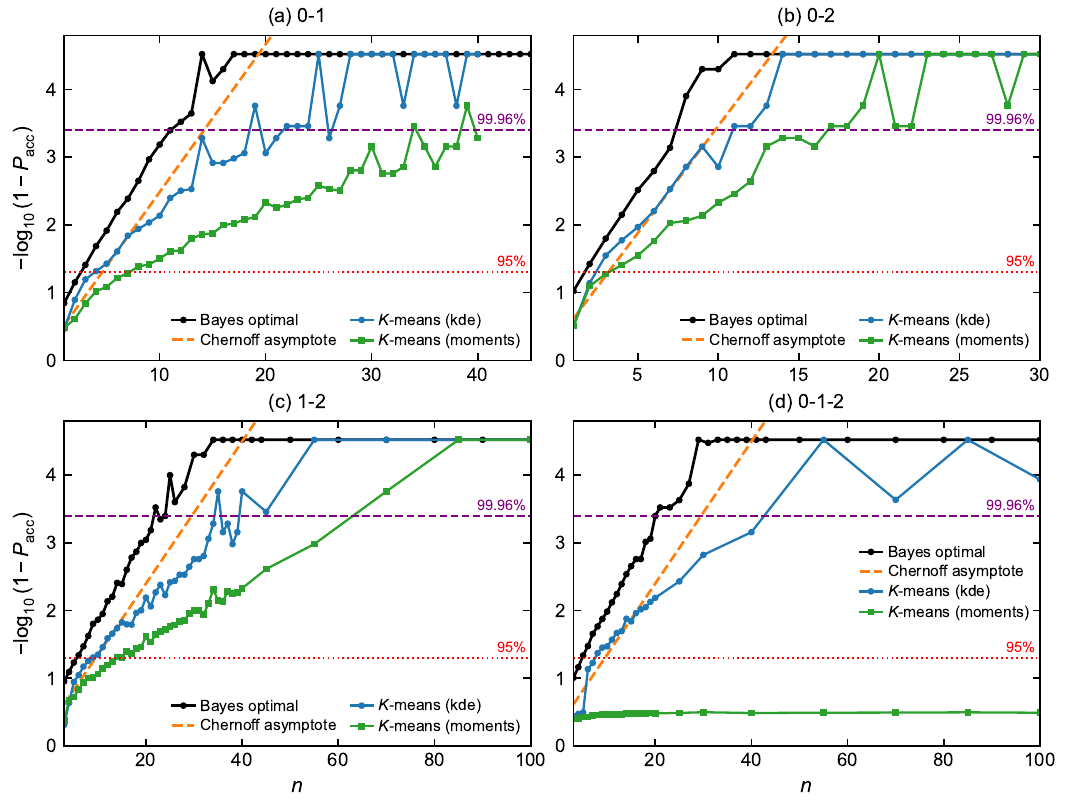}
\caption{Under fixed parameters: (a-c) the pairwise discrimination ($0-1$, $0-2$, $1-2$) results and (d) the three-class discrimination ($0-1-2$) results of the bare cavity state, the single-atom coupled state and the double-atom coupled state. $n$ represents the number of sampling points. The methods include the Bayesian optimal decision, Chernoff information, and two features of the $K$-means. The negative logarithm coordinate at the zero-error point gives positive infinity. We truncate it at 4.52 since the error rate is lower than the resolution of a single point measurement. }
\label{fig2}
\end{figure}

Nevertheless, hypothesis testing often involves errors. We define the following $\alpha$ error $\alpha=\int_{N'}p_N(X)\tr{d}x$ and $\beta$ error $\beta=\int_{N}p_{N'}(X)\tr{d}x$,
which respectively represent the situation where $H_{N}$ is wrongly identified as $H_{N'}$ (where $N'=0,1,2$), and $H_{N'}$ is wrongly identified as $H_{N}$. Thereby the prior error rate and the accuracy rate can then be expressed as $P_{\tr{err}}=(\alpha+\beta)/2$, and $P_{\tr{acc}}=1-P_{\tr{err}}=1-(\alpha+\beta)/2$. When there is only one sampling point $n=1$, the above integration can obtain an analytical solution:
\begin{align}
P_{\tr{acc}}(n=1)&=\frac{1}{2}\left[1+\frac{1}{2}\int_{N+N'} |p_N(X)-p_{N'}(X)|\tr{d}x \right].\label{302}
\end{align}
However, when using sparse sampling ($n>1$), the above integration will encounter difficulties in high-dimensional calculations.

We can evaluate it by Monte Carlo implementation. For each true atom number, $\widetilde{N}$ samples ($2\times 10^4$ for the pairwise tasks involving the bare cavity state, and $10^4$ otherwise) are drawn from $p_N$ and classified by Eq.~\eqref{301}. The fraction classified correctly estimates the accuracy with standard error
\begin{align}
\sqrt{\frac{p_\tr{acc}\cdot p_\tr{err}}{\widetilde{N}}}
\le \frac{p_\tr{acc}+ p_\tr{err}}{2\sqrt{\widetilde{N}}}
\lesssim 0.005.
\end{align}
All hypotheses are evaluated on the same realized samples, so that no additional generation noise enters the comparison between them.

The error rate is bounded by the Chernoff bound~\cite{Chernoff52, Nielsen13, D'Anjou21}. For $n$ samples, it is given by
\begin{align}
P_{\tr{err}}(n)\le\frac{1}{2} \tr{e}^{-n\widetilde{C}},
\end{align}
with the Chernoff bound $\widetilde{C}=-\min_{0<s<1}\left\{\ln\int p_{N}^{s}(X)p_{N'}^{1-s}(X)\tr{d}x\right\}$. The accuracy rate grows with the exponent $\widetilde{C}$, and each sample cuts the error by a factor $\exp\left(-\widetilde{C}\right)$. Take the equality when $n\to \infty$, and $\widetilde{C}$ is asymptotically exact for the Bayesian optimal test.

\section{Bayesian analysis}\label{903}

The Monte Carlo calculation based on the Bayesian optimal decision (black solid curve) and Chernoff asymptote (orange dashed curve) results are shown in Fig.~$\ref{fig2}$. There are four tasks: $0-1$, $0-2$ and $1-2$ represent the pairwise distinctions for the bare cavity state, the single-atom coupled state, and the double-atom coupled state respectively (see Fig.~$\ref{fig2}$(a)-(c)); $0-1-2$ is the three-category classification of states mentioned above (see Fig.~$\ref{fig2}$(d)). The horizontal axis is the number of sampling points required $n$, and the vertical axis represents the accuracy rate of discrimination. We plot the vertical axis as $-\log_{10}(1-P_{\tr{acc}})$. In this coordinate the Chernoff bound $\frac{1}{2} \exp\left(-n\widetilde{C}\right)$ is a straight line. We preset two accuracy rates of $95\%$ and $99.96\%$ (red dashed line and purple dashed line), and observe the $n$ value corresponding to the point where the Bayes curve and the Chernoff curve first reached these two accuracy rates. Specific data results are shown in Table~$\ref{table201}$.

\begin{table}[b]
\caption{Sampling requirements at fixed parameters
($g=2\pi \times 100\ \tr{MHz}$, $\kappa=2\pi \times 32.5\ \tr{MHz}$, $\gamma=2\pi \times 3\ \tr{MHz}$). $n_{95}$ and $n_{99.96}$ are the least sampling point numbers reaching $95\%$ and $99.96\%$ accuracy. Superscript C is the Chernoff asymptote and B is the Monte Carlo implement based on the Bayesian optimal decision.}
\label{table201}
\begin{ruledtabular}
\begin{tabular}{lccccc}
Task & $\widetilde{C}$ & $n_{95}^{\tr{C}}$ & $n_{95}^{\tr{B}}$ &
$n_{99.96}^{\tr{C}}$ & $n_{99.96}^{\tr{B}}$ \\
\hline
$0-1$ & 0.503 & 4.6 & 3 & 14.2 & 11 \\
$0-2$ & 0.728 & 3.2 & 2 & 9.8 & 8 \\
$1-2$ & 0.242 & 9.5 & 6 & 29.5 & 22 \\
$0-1-2$ & 0.242 & 9.5 & 5 & 29.5 & 20 \\
\end{tabular}
\end{ruledtabular}
\end{table}

According to the results, it is straightforward to distinguish between the bare cavity state and the atomic coupled state due to the vacuum Rabi splitting and then the transmission at the resonance center is suppressed. We can also see the more atoms there are, the easier it is to distinguish when atoms number $N\le 2$. However, we need more $n$ to distinguish between single atom coupled state and double atom coupled state, since both of them have the split and the probability density distribution functions of these two are significantly overlapping which increases the difficulty of distinction (see Fig.~$\ref{fig1}$(b)). By the way, we can also observe the consistency. The Bayes curve is always higher than the Chernoff curve which is in line with the Bayesian optimal decision theory. When $n = 1$, the Bayesian optimal accuracy rate can also be directly verified by the Eq.~$\eqref{302}$.

\section{Unsupervised machine learning}\label{904}

\begin{table}[t]
\caption{$K$-means sampling requirements at fixed parameters. The two-moment feature fails to reach the thresholds in the $0-1-2$ task within $n\le 100$ (saturates at $67\%$ accuracy). }
\label{table202}
\begin{ruledtabular}
\begin{tabular}{lcccc}
 & \multicolumn{2}{c}{KDE} & \multicolumn{2}{c}{Two-moment} \\
Task & $n_{95}$ & $n_{99.96}$ & $n_{95}$ & $n_{99.96}$ \\
\hline
$0-1$ & 4 & 19 & 8 & 34 \\
$0-2$ & 3 & 11 & 4 & 17 \\
$1-2$ & 9 & 35 & 14 & 70 \\
$0-1-2$ & 8 & 55 & --- & --- \\
\end{tabular}
\end{ruledtabular}
\end{table}

The use of Bayesian optimal decision requires the probability density function of each state. However using unsupervised machine learning can avoid this prior assumption. We employ the $K$-means method, hoping to achieve an accuracy rate that can be obtained without model training solely based on the geometric features of the samples. For each $n$, we generate 800 samples per state, separate them into training (70\%) and test (30\%) sets, and then repeat the procedure 12 times. $K$-means method operates on standardized features, and cluster labels are aligned with the true labels by the Hungarian algorithm before computing the accuracy.

We compare two types of features of the samples. One of the type is the two-moment feature $(\bar{x},\bar{|x|})$, which researches on the mean and the absolute mean of each sample. Another type is the kernel density estimation (KDE) feature, which maps each sample to a 21-dimensional vector. Gaussian kernels of bandwidth $h= \kappa+ \gamma = 35.5\ \tr{MHz}$ are placed at the $n$ points and averaged on a fixed grid of 21 points covering $[-250,+250]\ \tr{MHz}$. In this way, it can more specifically reflect different samples. Results of these two features are presented respectively as green curve and blue curve that shown in Fig.~$\ref{fig2}$. Detailed data can be found in Table~$\ref{table202}$.

\begin{figure}[h]
\centering
\includegraphics[width=1.01 \linewidth]{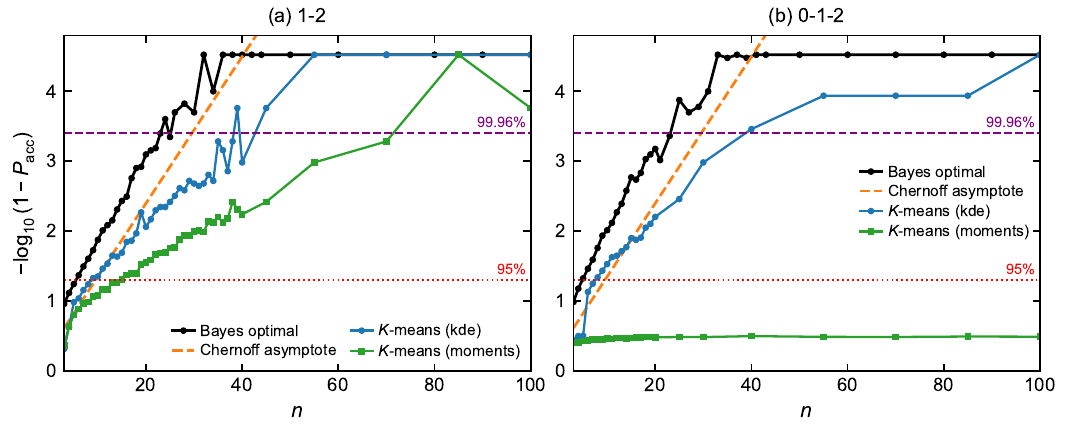}
\caption{Under drift parameters within the experimental uncertainties ($g\in 2\pi\times [99.2,100.8]$~MHz, $\kappa\in 2\pi\times [32,33]$~MHz, $\gamma=2\pi\times 3$~MHz): (a) the atomic coupled states pairwise discrimination ($1-2$) results and (b) the three-class discrimination ($0-1-2$) results. $n$ represents the number of sampling points. The methods include the Bayesian optimal decision, Chernoff information, and two features of the $K$-means. }
\label{fig3}
\end{figure}

By using KDE feature, we can reduce the minimum numbers of sampling points that required to achieve an accuracy rate of 95\% and 99.96\%.  We can distinguish the bare cavity state and atomic coupled state. Even only 35 sampling points, far less than the two-moment feature needs, can we tell the single-atom coupled state and the double-atom coupled state apart at a high accuracy rate. Especially when distinguish all three states, the two-moment feature almost loses all the advantages and obtains no result in our sparse sampling experiment ($n\le 100$). The explanation is that the two-moment feature requires the mean and the absolute mean of each sample. And both the single-atom coupled state and the double-atom coupled state are even functions with a bimodal structure. After taking the two-moment feature, a large amount of overlap will be generated, which will lead to a significant decrease in accuracy. By the way, we can see that the main difficulty in distinguishing different states lies in the distinction of the pairwise of the atomic coupled states and thus the distinction of the three-category classification.

\begin{table}[h]
\caption{Sampling requirements at drift parameters within the experimental uncertainties ($g\in 2\pi\times [99.2,100.8]$~MHz, $\kappa\in 2\pi\times [32,33]$~MHz, $\gamma=2\pi\times 3$~MHz). $n_{95}$ and $n_{99.96}$ are the least sampling point numbers reaching $95\%$ and $99.96\%$ accuracy. Superscript KDE is the KDE feature and B is the Monte Carlo implement based on the Bayesian optimal decision. }
\label{table203}
\begin{ruledtabular}
\begin{tabular}{lccccc}
Task & $\widetilde{C}$ & $n_{95}^{\tr{B}}$ & $n_{99.96}^{\tr{B}}$ &
$n_{95}^{\tr{KDE}}$ & $n_{99.96}^{\tr{KDE}}$ \\
\hline
$0-1$ & 0.503 & 3 & 11 & 5 & 18 \\
$0-2$ & 0.728 & 2 & 8 & 3 & 11 \\
$1-2$ & 0.242 & 6 & 23 & 9 & 39 \\
$0-1-2$ & 0.242 & 5 & 25 & 8 & 40 \\
\end{tabular}
\end{ruledtabular}
\end{table}

\section{Extended Studies: Parameter Drift, Good-Cavity Limit, and Weak-Coupling Limit}\label{905a}

The methods we applied above are useful and inspiring. However in specific experiments, the coherent coupling strength $g$ and decay rate $\kappa$ usually drift in a small range. When parameters $\lambda_N (=g, \kappa)$ drift, the likelihood function becomes marginal:
\begin{align}
L_N(X)=\int\prod_{i=1}^{n}p_N(X)\,\pi(\lambda)\,\tr{d}\lambda,
\end{align}
where $\pi(\lambda)$ is the prior. The product is inside the integral because the $n$ samples share the same parameter realization. As a comparison, we consider the drift parameters in reference~\cite{Grinkemeyer25}. When $g\in 2\pi\times [99.2,100.8]\ \tr{MHz}$, $\kappa\in 2\pi\times [32,33]\ \tr{MHz}$, we re-perform experiments using Chernoff asymptote, Monte Carlo implement with Bayesian optimal decision, and $K$-means method from unsupervised machine learning to distinguish three states.
Due to the narrow drift window, and the integrand varies smoothly over it, numerically the integral is replaced by an average over a $21\times21$ grid in $(g,\kappa)$. The results are shown in Fig.~$\ref{fig3}$ and Table~$\ref{table203}$.

Under the circumstance of the small drift of parameters, the distinction between the bare cavity state and the atomic coupled state does not differ significantly from the results obtained with fixed parameters. The number of sampling points required for distinguishing three states increases slightly.

The three-category problem is currently the bottleneck. We expect that as the decay rate of the cavity $\kappa$ decreases, the self-dissipation of the cavity will be suppressed, and the states will become easier to distinguish. Therefore we specially design two additional cavity parameters with $2\pi \times 10\ \tr{MHz}$ and $2\pi \times 3\ \tr{MHz}$ and obtain their corresponding normalized transmission spectra shown in Fig.~$\ref{fig1}\tr{(c-d)}$.

\begin{figure}
\centering
\includegraphics[width=1.01 \linewidth]{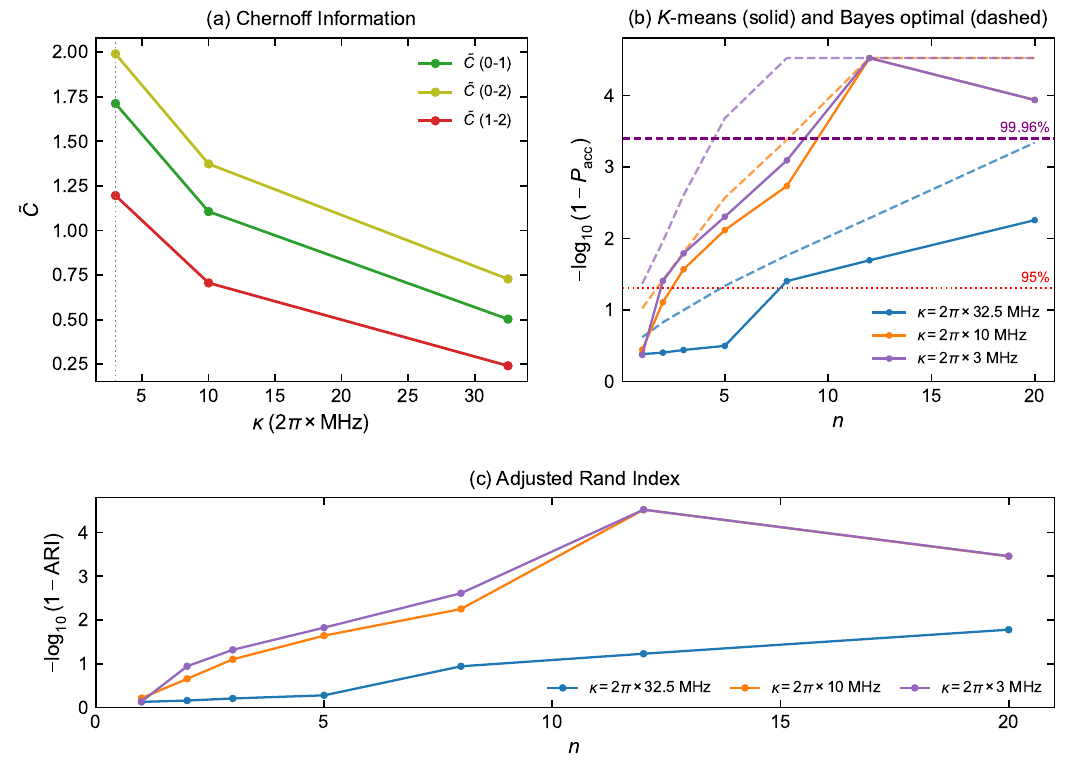}
\caption{Good-cavity limit: (a) The Chernoff bound $\widetilde{C}$ of the pairwise discrimination. (b) Comparison of the results of the $K$-means (KDE) method and Bayesian optimal decision in the three-class discrimination. $n$ represents the number of sampling points. (c) Adjusted Rand index (ARI). As $\kappa$ decreases, the ARI increases, indicating a better discrimination.}
\label{fig4}
\end{figure}

We can observe that as $\kappa$ decreases, the spectral peaks become increasingly sharp and the spectra should be intuitively distinguished more easily. The pairwise distinctions results of Chernoff bound and three-category classification results are shown in Fig.~$\ref{fig4}$(a-b). We can observe that as $\kappa$ decreases, $\widetilde{C}$ grows monotonically which indicates the discrimination of atomic states becomes greater. And both Bayesian optimal decision and $K$-means method (KDE) present better trends: The number of sampling points required to achieve a high accuracy rate gradually decreases. Especially when the cavity dissipation $\kappa$ is reduced to the same order of magnitude as the atomic dissipation $\gamma$, achieving an accuracy of 95\% only requires about two atoms. Adjusted Rand index (ARI) is used to measure the similarity between the classification results and the actual situation. The closer the ARI value is to $+1$, the better the classification is (see Fig.~$\ref{fig4}$(c)).

\begin{figure}
\centering
\includegraphics[width=1.01 \linewidth]{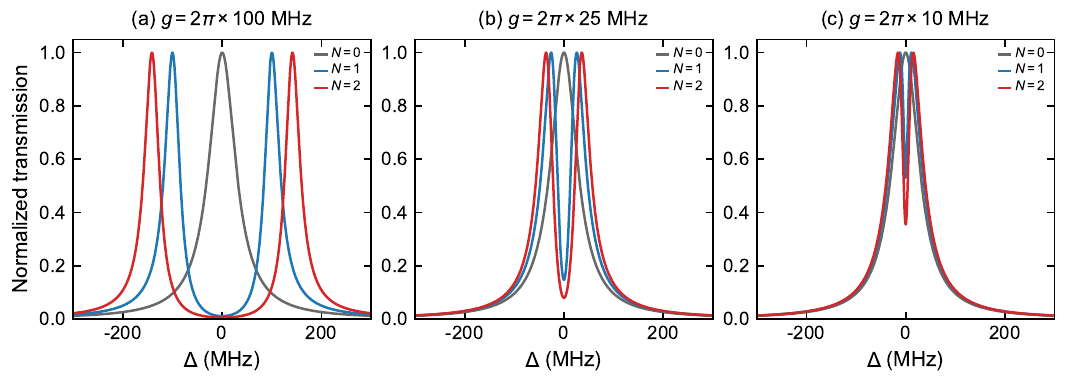}
\caption{Weak-coupling limit: As $g$ decreses, the overlap between spectra increases, making it increasingly difficult to distinguish different atomic populations using only a limited number of sampling points. }
\label{fig5}
\end{figure}

\begin{figure}
\centering
\includegraphics[width=0.7 \linewidth]{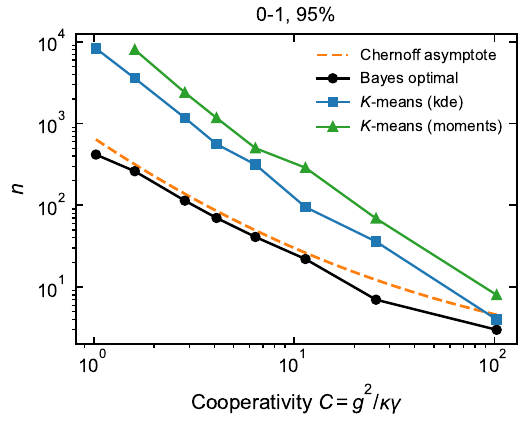}
\caption{Weak-coupling limit of $0-1$ task: Sampling requirements as $g$ decreases from $2\pi\times 100$~MHz to $2\pi\times 10$~MHz at 95\% accuracy.}
\label{fig6}
\end{figure}

A weaker atom-cavity coupling strength $g$ corresponds to a higher degree of non-destructiveness. Therefore we focus on the weak-coupling regime as illustrated by the spectra in Fig.~$\ref{fig5}$. As $g$ decreases, the overlap between spectra increases, making it increasingly difficult to distinguish different atomic populations using only a limited number of sampling points. For simplicity, we consider the weak-coupling limit for the bare cavity and single-atom states, with results summarized in Table~$\ref{table204}$ and Fig.~$\ref{fig6}$. We find that as $g$ decreases, the number of samples required to achieve 95\% accuracy increases significantly for both Bayesian optimal decision and unsupervised machine learning. The required sample number is approximately inversely proportional to the cooperativity $C$. The double-log data lie essentially on curves that are well fitted by straight lines, \(\ln (n_{\min})=-a\ln C+b\) ($n_{\min}\propto 1/C^{a}$), with
\(a=(1.23,1.29,1.72,1.67)\) and
\(B=(6.31,6.42,8.93,9.56)\), corresponding to the Chernoff asymptote, the Bayes optimal bound, \(K\)-means (kde), and \(K\)-means (moments), respectively.

\begin{table}[h]
\caption{Weak-coupling limit of $0-1$ task: Sampling requirements as $g$ decreases from $2\pi\times 100$~MHz to $2\pi\times 10$~MHz. ($\kappa= 2\pi\times 32.5$~MHz, $\gamma=2\pi\times 3$~MHz). $n_{95}$ is the least sampling point numbers reaching $95\%$ accuracy. Superscript B is the Monte Carlo implement based on the Bayesian optimal decision, KDE is the KDE feature, M is the two-moment feature. The sampling number is limited to a maximum of $n=10000$. }
\label{table204}
\begin{ruledtabular}
\begin{tabular}{lccccc}
$0-1$ &  $n_{95}^{\tr{B}}$ & $n_{95}^{\tr{KDE}}$ & $n_{95}^{\tr{M}}$ \\
\hline
$g$ &  3 & 4 & 8  \\
$g/2$ &  7 & 36 & 69  \\
$g/3$ &  22 & 95 & 288  \\
$g/4$ &  41 & 315 & 500  \\
$g/5$ &  70 & 560 & 1173  \\
$g/6$ &  114 & 1173 & 2393  \\
$g/8$ &  261 & 3578 & 8000  \\
$g/10$ &  417 & 8300 & >10000  \\
\end{tabular}
\end{ruledtabular}
\end{table}

\section{Conclusion}\label{905}
In summary, we estimate the minimum sampling cost of atom-number readout for the cavity-assisted nondestructive measurement of atom states with Bayesian estimation and unsupervised clustering methods. A Monte Carlo implementation of the Bayesian optimal decision yields the exact minimum number of sampling points at any target accuracy. The Chernoff information gives the asymptotic scaling of the error rate with the number of sampling points. Unsupervised $K$-means clustering quantifies the performance achievable without a model or labeled data.

With the parameters from the experiment of Lukin's group~\cite{Grinkemeyer25}, we find that only several sampling points are needed to reach an accuracy rate of 95\% and several tens of points to 99.96\%. The bottleneck is the pairwise distinction of atomic coupled states, whose split doublets overlap substantially. And $K$-means with the KDE feature comes close to the Bayesian result at the 95\% level. It can therefore serve as a model-free online monitor of readout quality. The two moment feature saturates prematurely in the three-class task because its dimensionality is insufficient. Moreover, parameter drift within the small experimental range leaves the 95\% accuracy basically unchanged and affects the 99.96\% accuracy only marginally. By the way, the discrimination improves markedly in the good-cavity limit. However, in the weak-coupling limit, we find the minimum sample cost is approximately inversely proportional to the cooperativity.

The present analysis rests on some idealized assumptions: detector efficiency and dark counts are not included. The atom number is also restricted to $N\le 2$. Future work will extend the framework to realistic noisy-detection models, to adaptive optimization of the sampling positions, and to check-operator readout with real-time feedback for quantum error correction.

\begin{acknowledgments}
This work was supported by the National Natural Science Foundation of China (NSFC) under Grant No. 12574297 and the Natural Science Foundation of Sichuan Province under Grant No. 2025ZNSFSC0058.
\end{acknowledgments}

\end{document}